\PassOptionsToPackage{unicode}{hyperref}
\PassOptionsToPackage{hyphens}{url}
\PassOptionsToPackage{dvipsnames,svgnames,x11names}{xcolor}
\documentclass[
  12pt,
]{article}
\usepackage{xcolor}
\usepackage{amsmath,amssymb}
\usepackage{iftex}
\ifPDFTeX
  \usepackage[T1]{fontenc}
  \usepackage[utf8]{inputenc}
  \usepackage{textcomp} 
\else 
  \ifXeTeX
    \usepackage{mathspec} 
  \else
    \usepackage{unicode-math} 
  \fi
  \defaultfontfeatures{Scale=MatchLowercase}
  \defaultfontfeatures[\rmfamily]{Ligatures=TeX,Scale=1}
\fi
\usepackage{lmodern}
\ifPDFTeX\else
\fi
\IfFileExists{upquote.sty}{\usepackage{upquote}}{}
\IfFileExists{microtype.sty}{
  \usepackage[]{microtype}
  \UseMicrotypeSet[protrusion]{basicmath} 
}{}
\makeatletter
\@ifundefined{KOMAClassName}{
  \IfFileExists{parskip.sty}{%
    \usepackage{parskip}
  }{
    \setlength{\parindent}{0pt}
    \setlength{\parskip}{6pt plus 2pt minus 1pt}}
}{
  \KOMAoptions{parskip=half}}
\makeatother
\makeatletter
\ifx\paragraph\undefined\else
  \let\oldparagraph\paragraph
  \renewcommand{\paragraph}{
    \@ifstar
      \xxxParagraphStar
      \xxxParagraphNoStar
  }
  \newcommand{\xxxParagraphStar}[1]{\oldparagraph*{#1}\mbox{}}
  \newcommand{\xxxParagraphNoStar}[1]{\oldparagraph{#1}\mbox{}}
\fi
\ifx\subparagraph\undefined\else
  \let\oldsubparagraph\subparagraph
  \renewcommand{\subparagraph}{
    \@ifstar
      \xxxSubParagraphStar
      \xxxSubParagraphNoStar
  }
  \newcommand{\xxxSubParagraphStar}[1]{\oldsubparagraph*{#1}\mbox{}}
  \newcommand{\xxxSubParagraphNoStar}[1]{\oldsubparagraph{#1}\mbox{}}
\fi
\makeatother

\usepackage{longtable,booktabs,array}
\usepackage{calc} 
\usepackage{etoolbox}
\makeatletter
\patchcmd\longtable{\par}{\if@noskipsec\mbox{}\fi\par}{}{}
\makeatother
\IfFileExists{footnotehyper.sty}{\usepackage{footnotehyper}}{\usepackage{footnote}}
\makesavenoteenv{longtable}
\usepackage{graphicx}
\makeatletter
\newsavebox\pandoc@box
\newcommand*\pandocbounded[1]{
  \sbox\pandoc@box{#1}%
  \Gscale@div\@tempa{\textheight}{\dimexpr\ht\pandoc@box+\dp\pandoc@box\relax}%
  \Gscale@div\@tempb{\linewidth}{\wd\pandoc@box}%
  \ifdim\@tempb\p@<\@tempa\p@\let\@tempa\@tempb\fi
  \ifdim\@tempa\p@<\p@\scalebox{\@tempa}{\usebox\pandoc@box}%
  \else\usebox{\pandoc@box}%
  \fi%
}
\def\fps@figure{htbp}
\makeatother

\NewDocumentCommand\citeproctext{}{}

\makeatletter
 \let\@cite@ofmt\@firstofone
 \def\@biblabel#1{}
 \def\@cite#1#2{{#1\if@tempswa , #2\fi}}
\makeatother
\newlength{\cslhangindent}
\newlength{\csllabelwidth}
\newenvironment{CSLReferences}[2] 
 {\begin{list}{}{%
  \setlength{\itemindent}{0pt}
  \setlength{\leftmargin}{0pt}
  \setlength{\parsep}{0pt}
  \ifodd #1
   \setlength{\leftmargin}{\cslhangindent}
   \setlength{\itemindent}{-1\cslhangindent}
  \fi
  \setlength{\itemsep}{#2\baselineskip}}}
 {\end{list}}
\usepackage{calc}

\usepackage{amsmath,amssymb,amsfonts,amsthm}
\ifPDFTeX
  \usepackage{bm}
  \providecommand{\symbfit}[1]{\bm{#1}}
\else
  \usepackage{mathfont}
\fi
\usepackage{hyperref}
\usepackage[capitalise,noabbrev]{cleveref}
\usepackage[noblocks]{authblk}

\usepackage{setspace}
\makeatletter
\@ifpackageloaded{caption}{}{\usepackage{caption}}
\AtBeginDocument{%
\ifdefined\contentsname
  \renewcommand*\contentsname{Table of contents}
\else
  \newcommand\contentsname{Table of contents}
\fi
\ifdefined\listfigurename
  \renewcommand*\listfigurename{List of Figures}
\else
  \newcommand\listfigurename{List of Figures}
\fi
\ifdefined\listtablename
  \renewcommand*\listtablename{List of Tables}
\else
  \newcommand\listtablename{List of Tables}
\fi
\ifdefined\figurename
  \renewcommand*\figurename{Figure}
\else
  \newcommand\figurename{Figure}
\fi
\ifdefined\tablename
  \renewcommand*\tablename{Table}
\else
  \newcommand\tablename{Table}
\fi
}
\@ifpackageloaded{float}{}{\usepackage{float}}
\floatstyle{ruled}
\@ifundefined{c@chapter}{\newfloat{codelisting}{h}{lop}}{\newfloat{codelisting}{h}{lop}[chapter]}
\floatname{codelisting}{Listing}

\makeatother
\makeatletter
\@ifpackageloaded{caption}{}{\usepackage{caption}}
\@ifpackageloaded{subcaption}{}{\usepackage{subcaption}}
\makeatother
\usepackage{bookmark}
\IfFileExists{xurl.sty}{\usepackage{xurl}}{} 
\makeatletter
\@ifundefined{xmpquote}{}{}
\makeatother
\hypersetup{
  pdftitle={Prior data: an easier way to include real-world judgements in Bayesian analyses},
  pdfauthor={Christopher H. Jackson; Robert J. B. Goudie},
  colorlinks=true,
  linkcolor={blue},
  filecolor={Maroon},
  citecolor={Blue},
  urlcolor={Blue},
  pdfcreator={LaTeX via pandoc}}

\title{Prior data: an easier way to include real-world judgements in
Bayesian analyses}

\author{
      {Christopher H. Jackson}~\\
          MRC Biostatistics Unit, University of Cambridge~\\
      \footnotesize
      East Forvie Building, Robinson Way, Cambridge Biomedical Campus,
Cambridge, United Kingdom, CB2 0SR~\\
      
        \href{mailto:chris.jackson@mrc-bsu.cam.ac.uk}{chris.jackson@mrc-bsu.cam.ac.uk}
    \and
      {Robert J. B. Goudie}~\\
          MRC Biostatistics Unit, University of Cambridge~\\
      \footnotesize
      ~\\
      
        \href{mailto:robert.goudie@mrc-bsu.cam.ac.uk}{robert.goudie@mrc-bsu.cam.ac.uk}
    \and
  }

\date{2026-12-18}

\begin{document}
\maketitle

\urlstyle{tt}
\newcommand{\bpsi}{{\symbfit{\psi}}}
\newcommand{\btheta}{{\symbfit{\theta}}}
\newcommand{\bbeta}{\symbfit{\beta}}
\newcommand{\bgamma}{\symbfit{\gamma}}
\newcommand{\blambda}{\symbfit{\lambda}}
\newcommand{\x}{{\mathbf{x}}}
\newcommand{\y}{{\mathbf{y}}}
\newcommand{\z}{{\mathbf{z}}}
\newcommand{\h}{{\mathbf{h}}}
\newcommand{\ybar}{{\overline{y}}}
\newtheorem{principle}{Principle}
\newtheorem{proposition}{Proposition}

\begin{abstract}

In applied data analyses, we usually know something beforehand
about the quantities we are observing.  However, it can be
difficult to convert this knowledge into priors for the
parameters in a Bayesian model.  This paper presents a
practicable approach to including this kind of real-world
knowledge in Bayesian models, based on expressing it as data.
This is particularly useful when the parameters do not have
direct interpretations, and our knowledge is about complex
functions of these parameters. 

In this approach, the ``prior data'' is conceived as the additional
knowledge that would update a prior uninformed by these judgements to
an informed prior.  The observed data are then analysed jointly with
the prior data, under the uninformed prior.  This is a more
transparent alternative to previous approaches where optimization is
used to search for priors that best fit the judgements, which is
computationally challenging and not guaranteed to give a unique
solution.  In our approach, the expert's additional knowledge is
clearly separated from the ``uninformed'' prior.  The uninformed prior
is specified explicitly and can be subjected to sensitivity analysis.
The prior data can be determined with a fast and reliable
computational procedure.

This paper presents the theory behind prior data, and methods for
computing it in general models where we have elicited judgements about
the probability of a binary observed outcome or the expectation of a
continuous outcome.  We present two case studies: eliciting survival
in a flexible parametric survival model, and eliciting height at
different ages in a nonlinear growth model, where we find that prior
judgments can be confidently expressed as data without difficult
computation.  \end{abstract}

\section{Introduction}\label{sec-intro}

Suppose we want to do a Bayesian analysis of data \({\mathbf{x}}\) under
a model with probability density \(f({\mathbf{x}}|{\symbfit{\theta}})\).
We have some background information or judgements from an ``expert''
that we would like to represent in a prior \(p_e({\symbfit{\theta}})\).
However, we suppose we cannot easily express this prior in terms of
\({\symbfit{\theta}}\), because some of the parameters that comprise
\({\symbfit{\theta}}\) are not directly interpretable. Instead, the
information we have is about a derived parameter \(\phi =
g({\symbfit{\theta}})\) that has a direct interpretation, such as the
probability of an event or the mean of a continuous outcome, but the
function \(g()\) is too complex to allow the prior for
\({\symbfit{\theta}}\) to be analytically deduced.

For example, consider a parametric survival model where the hazard
function \(h(t|{\symbfit{\theta}})\) is a spline function of time
(Brilleman et al. 2020; Jackson 2023) (Section~\ref{sec-survival}). The
parameters \({\symbfit{\theta}}\) are the coefficients of the spline
basis terms, and are not directly interpretable. However, the survival
function \(S(t|{\symbfit{\theta}})\) can be deduced as an analytic
function of \({\symbfit{\theta}}\). We could elicit information about
the survival probability \(\phi =
g({\symbfit{\theta}}) = S(t_0 | {\symbfit{\theta}})\) at a time
\(t=t_0\), but deducing the implied distribution for
\({\symbfit{\theta}}\) would be hard.

To check that priors are consistent with beliefs about outcomes, it is
common to informally examine outcomes simulated from the prior or prior
predictive distribution, and revise the prior if needed (Gabry et al.
2019; Gelman et al. 2020). More formally, we might search for the prior
that best fits judgements about the outcomes. Hartmann et al. (2020)
proposed using optimisation to learn the parameters of the prior which
minimise the discrepancy between the prior and the elicited
distribution, when the elicited information is expressed as
probabilities on a discretised space of outcomes and modelled with a
Dirichlet distribution. Bockting et al (2024, 2025) used stochastic
gradient descent to fit priors to general elicited information,
including very flexible priors defined as normalising flows. Manderson
and Goudie (2026) focused on a Bayesian optimisation procedure for a
similar task. In these optimisation-based approaches, it is generally
acknowledged that there may not be a unique prior that fits the elicited
information. The optimisation procedure then faces the challenge of
exploring a surface that is practically flat with respect to one or more
prior parameters. Manderson and Goudie (2026) partially addressed this
by considering secondary objectives such as maximising prior
uncertainty, but the result is still not guaranteed to be unique.

We propose a more transparent and computationally simpler approach to
this problem, based on expressing the prior information as synthetic
data that we call \emph{prior data}. To illustrate the idea in a trivial
example, suppose we want to estimate the probability \(\theta\) of a
binary event. We start with a vague prior, the improper \(Beta(0,0)\),
say, and then elicit information about \(\theta\) from an expert. If the
elicited information is interpreted as a \(Beta(y, n-y)\) distribution,
this can be seen as the posterior from observing \(y\) independent
events out of \(n\) observations given a \(Beta(0,0)\) prior. Therefore
the \emph{additional} knowledge provided by the expert, relative to our
original vague prior, is equivalent to the dataset \(\{y;n\}\). Then if
we observe further data, we can obtain the posterior identically by
either analysing this data alone under a \(Beta(y,n-y)\) prior, or
analysing it jointly with \((y,n)\) under the \(Beta(0,0)\) prior.
Either way, our prior information consists of the original vague prior
supplemented with the expert's additional information. A similar idea of
``prior data'' was suggested by Greenland (2006), who defined this as
the data which, when used to estimate a parameter in a frequentist
analysis, would give a confidence interval matching the prior credible
interval, though only in the context of simple 2x2 tables.

In this paper, we give a fully Bayesian definition of prior data: as the
data which would update an uninformed prior to the expert-informed
prior. We provide a way to compute it in general models, allowing
elicited information about typical real-world quantities such as
probabilities and expectations to be used directly. Our philosophy is to
enable all real-world information to be used transparently. In analyses
that use this method:

\begin{enumerate}
\def\labelenumi{\arabic{enumi}.}
\item
  model parameters that we can directly interpret can be given explicit
  priors based on background information,
\item
  model parameters without direct interpretations can be given weakly
  informative or vague ``default'' priors that are subject to
  sensitivity analysis as usual,
\item
  judgements about real-world information relating to functions of
  parameters are converted to synthetic data, and analysed jointly with
  the observed data using the priors defined in steps 1--2.
\end{enumerate}

In Section~\ref{sec-theory} we explain the formal Bayesian justification
behind this procedure. In Section~\ref{sec-simple} we illustrate it in
the simplest models, including cases where the prior data can be deduced
analytically. An efficient procedure to compute prior data, based on
importance sampling and low-dimensional optimisation, is described in
Section~\ref{sec-computing}. In Section~\ref{sec-applications}, we
present applications to survival analysis (where the elicited quantity
is a probability) and a growth model for human height (where the
elicited quantity is the expectation of a continuous outcome). We
conclude with discussion of extensions to the method.

\section{Theory behind expressing prior judgements as
data}\label{sec-theory}

In this section, we use the notation \(p_K(X)\) to refer to the
probability distribution of a quantity \(X\) under a state of knowledge
\(K\), rather than referring to a specific probability density function.
Similarly we use \(p_K(X|Y)\) for the distribution of \(X\) conditioned
on another random variable \(Y\).

We have a model for observed data \({\mathbf{x}}\) with explicit
parameters \({\symbfit{\theta}}\), so we can write down a sampling model
for \({\mathbf{x}}\) in terms of \({\symbfit{\theta}}\). Our prior
information includes an elicited distribution (or summaries of a
distribution) for some quantity of interest \(\phi =
g({\symbfit{\theta}})\), where \(g\) is a deterministic function. We
suppose it is difficult to obtain an explicit prior for
\({\symbfit{\theta}}\). That is, the expert can state their belief about
\(\phi\), but we cannot deduce their belief about
\({\symbfit{\theta}}\), \(p_e({\symbfit{\theta}})\), that we would like
to use as a prior in an analysis of \({\mathbf{x}}\). Furthermore, there
is not necessarily a unique \(p_e({\symbfit{\theta}})\) which produces
the elicited information for \(\phi\).

To resolve these problems, we suppose that the information in \(p_e\)
can be partitioned into two sources:

\begin{enumerate}
\def\labelenumi{(\alph{enumi})}
\item
  the knowledge we (including the expert) had before obtaining the
  information about \(\phi\). We suppose we can write this down as a
  prior \(p_v({\symbfit{\theta}})\). In our examples, \(p_v\) is vague,
  but in principle it could be substantive.
\item
  the additional information that would update \(p_v\) to the
  expert-informed distribution \(p_e\). We aim to represent this as a
  synthetic dataset \({\mathbf{y}}\).
\end{enumerate}

Specifically, we define the \emph{prior data} \({\mathbf{y}}\) as any
dataset, conditionally independent of \({\mathbf{x}}\) given
\({\symbfit{\theta}}\), for which \(p_e(\phi)\), the expert's belief
about \(\phi\) under \(p_e({\symbfit{\theta}})\), equals the posterior
\(p_v(\phi|{\mathbf{y}})\) given the prior \(p_v({\symbfit{\theta}})\)
and data \({\mathbf{y}}\).

We also assume that \(p_e({\symbfit{\theta}})\) differs from
\(p_v({\symbfit{\theta}})\) only by representing more information about
\(\phi=g({\symbfit{\theta}})\) and no other aspects of
\({\symbfit{\theta}}\), that is,
\(p_e({\symbfit{\theta}}| \phi) = p_v({\symbfit{\theta}}|
\phi)\). With this assumption, \({\mathbf{y}}\) is also the dataset that
updates the expert's full belief about \({\symbfit{\theta}}\) from
\(p_v\) to \(p_e\):

\[p_e({\symbfit{\theta}}) = \int_\phi p_e({\symbfit{\theta}}|\phi)p_e(\phi) = \int_\phi p_v({\symbfit{\theta}}|\phi)p_e(\phi) = 
\int_\phi p_v({\symbfit{\theta}}|\phi)p_v(\phi|{\mathbf{y}}) = p_v({\symbfit{\theta}}|{\mathbf{y}})\]

We will show that a \({\mathbf{y}}\) satisfying this property exists in
plausible examples, within levels of precision that are typical for
elicited judgements \(p_e\). There may not be a unique \({\mathbf{y}}\),
but, for any \({\mathbf{y}}\) with this property, the resulting
posterior given \({\mathbf{x}}\) and \({\mathbf{y}}\) together under
\(p_v\) is the same as the posterior given \({\mathbf{x}}\) alone under
\(p_e\):

\[ p_e({\symbfit{\theta}}| {\mathbf{x}}) \propto p_e({\symbfit{\theta}})p({\mathbf{x}}| {\symbfit{\theta}})
 = p_v({\symbfit{\theta}}| {\mathbf{y}}) p({\mathbf{x}}| {\symbfit{\theta}})
 \propto p_v({\symbfit{\theta}}) p({\mathbf{y}}|{\symbfit{\theta}}) p({\mathbf{x}}| {\symbfit{\theta}})
 \propto p_v({\symbfit{\theta}}| {\mathbf{x}}, {\mathbf{y}}) \]

by conditional independence of \({\mathbf{x}}\) and \({\mathbf{y}}\).

In conclusion, we can fit the model we want that combines
\({\mathbf{x}}\) with the expert's knowledge, via analysing the observed
\({\mathbf{x}}\) and the synthetic prior dataset \({\mathbf{y}}\) in
combination, under a prior \(p_v({\symbfit{\theta}})\). We do not need
to explicitly specify \(p_e({\symbfit{\theta}})\). We just need to
specify \(p_v({\symbfit{\theta}})\), and deduce some \({\mathbf{y}}\)
that is compatible with the expert's stated judgement about \(\phi\)
under \(p_e({\symbfit{\theta}})\). Given \(p_v\) and having found such a
\({\mathbf{y}}\), the resulting posterior is uniquely defined.

While the choice of vague \(p_v()\) may be arbitrary, this is a familiar
and often unavoidable part of Bayesian analysis. Making its choice
explicit is more transparent than the optimisation approaches discussed
in the Introduction, which often give a non-unique solution without a
clear indication of what range of alternative priors would also fit the
elicited information.

\begin{figure}

\centering{

\pandocbounded{\includegraphics[keepaspectratio]{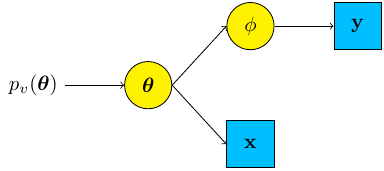}}

}

\caption{\label{fig-dag}Directed acyclic graph representing a model with
parameters \({\symbfit{\theta}}\) for analysing observed data
\(\mathbf{x}\) using prior data \({\mathbf{y}}\). The prior data gives
information about a directly interpretable quantity \(\phi\), defined as
a function of \({\symbfit{\theta}}\). Circles are unknowns, squares are
observed data, and directed edges denote deterministic or stochastic
relationships.}

\end{figure}%

The quantities and their conditional dependencies are illustrated as a
directed acyclic graph in Figure~\ref{fig-dag}.

It remains to derive \({\mathbf{y}}\). In our examples, we restrict
\({\mathbf{y}}\) to a simple structure and sampling model, with one of
the following forms.

\begin{enumerate}
\def\labelenumi{\arabic{enumi}.}
\item
  When the elicited information describes beliefs about a probability
  \(\phi\), \({\mathbf{y}}\) is a binomial outcome count with an
  associated denominator.
\item
  When the elicited information describes beliefs about the expectation
  \(\phi\) of a continuous quantity, \({\mathbf{y}}\) is taken to be an
  empirical mean with associated standard error, assumed to come from
  \(n\) implicit observations from a Normal distribution with sampling
  variance \(\sigma^2\) --- we do not need to specify \(n\) or
  \(\sigma\), just the standard error \(se = \sigma / \sqrt{n}\).
\end{enumerate}

\begin{figure}

\centering{

\pandocbounded{\includegraphics[keepaspectratio]{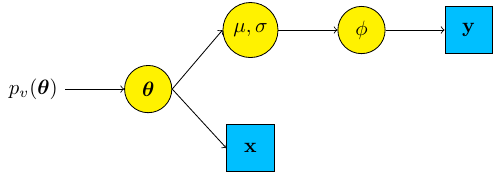}}

}

\caption{\label{fig-dag-pred}Directed acyclic graph for an analysis with
prior data where we elicit a predictive distribution, so that the prior
data \({\mathbf{y}}\) gives information about a predicted value \(\phi\)
of an observation from a distribution with parameters \(\mu,\sigma\).}

\end{figure}

This second form of \({\mathbf{y}}\) is also applicable when \(\phi\) is
the continuous \emph{observable} quantity itself, rather than its
expectation. The elicited distribution \(p_e(\phi)\) might then be
called a \emph{prior predictive} distribution rather than a prior, and
encodes beliefs about the variability between observations as well as
uncertainty about their expectation. The standard error \(se\) describes
uncertainty about what value will be observed for a particular data
point. This situation is illustrated in Figure~\ref{fig-dag-pred},
supposing that the observable \(\phi\) is generated from a distribution
with parameters \(\mu, \sigma\) (e.g.~a Normal).

In either case, \({\mathbf{y}}\) does not need to have the same
structure or distribution as \({\mathbf{x}}\), just that the parameters
of the model generating \({\mathbf{x}}\) and \({\mathbf{y}}\) are
functions of \({\symbfit{\theta}}\). Since we assume simple models for
\({\mathbf{y}}\), determining the posterior
\(p({\symbfit{\theta}}|{\mathbf{x}},{\mathbf{y}})\) will be not much
more difficult than obtaining \(p({\symbfit{\theta}}|{\mathbf{x}})\).

There may be more than one quantity \(\phi\) in the model informed by
elicited judgements. In these cases, we assume that different quantities
are informed by distinct sources of knowledge (e.g.~observations of
different individuals, or elicited distributions that are uncorrelated).
The corresponding prior datasets \({\mathbf{y}}\) are then conditionally
independent given \({\symbfit{\theta}}\).

To illustrate the principles, we start with situations where
\(p_v(\phi)\) and \(p_e(\phi)\) come from the same conjugate family,
hence \({\mathbf{y}}\) can be derived analytically. More generally,
\(p_v(\phi)\) will only be known through a Monte Carlo sample. Numerical
methods are then needed to determine \({\mathbf{y}}\) that best fits the
combination of \(p_v(\phi)\) and the information provided by the expert,
and these are explained in Section~\ref{sec-computing}. Applied
illustrations are presented in Section~\ref{sec-applications}, and
extensions to deal with models with covariates are explained in
Section~\ref{sec-covariates}.

\section{Prior data in simple models}\label{sec-simple}

\subsubsection{Conjugate inference for a binary
outcome}\label{conjugate-inference-for-a-binary-outcome}

Recall the example introduced in Section~\ref{sec-intro}, where there is
a binary outcome with probability \({\symbfit{\theta}}\). The vague
prior \(p_v({\symbfit{\theta}})\) before consulting the expert is the
improper \(Beta(0,0)\). The expert then provides information about
\(\phi={\symbfit{\theta}}\) which we interpret as a distribution
\(p_e({\symbfit{\theta}}) \equiv p_e(\phi)\),
\(\phi \sim Beta(y, n-y)\), and infer that \({\mathbf{y}}\) takes the
form of \(\{y;n\}\) with \(y\) events out of \(n\) observations. Hence,
if we have further data \({\mathbf{x}}= \{x;m\}\) of the same form that
we wanted to analyse under a binomial sampling model, we could
equivalently do this by either

\begin{itemize}
\item
  determining the posterior
  \(p({\symbfit{\theta}}| {\mathbf{x}}, {\mathbf{y}})\) given the
  ``prior data'' \({\mathbf{y}}\), the observed \({\mathbf{x}}=x\) and
  the prior \(p_v({\symbfit{\theta}}) = Beta(0,0)\)
\item
  determining the posterior \(p({\symbfit{\theta}}| {\mathbf{x}})\)
  given the data \({\mathbf{x}}\) alone, and the prior
  \(p_e({\symbfit{\theta}}) = Beta(y,n-y)\).
\end{itemize}

Both methods will give the same \(Beta(x+y,m+n-x-y)\) posterior.

For other choices of vague prior, say \(Beta(a_v, b_v)\), suppose the
elicited information about \(\phi={\symbfit{\theta}}\) is interpreted as
a \(Beta(a_e,b_e)\). The equivalent prior data can then be deduced
exactly as \(\{y;n\} = \{a_e - a_v ; a_e + b_e - a_v - b_v \}\), as long
as \(a_e - a_v\) and \(a_e + b_e - a_v - b_v\) are integers. If either
is not integer, we might choose the \(\{y;n\}\) for which the posterior
\(p({\symbfit{\theta}}| {\mathbf{y}})\) under the \(Beta(a_v, b_v)\)
prior matched the elicited quantiles most closely (see
Section~\ref{sec-computing}).

\subsubsection{Conjugate inference for a normal outcome with known
variance}\label{conjugate-inference-for-a-normal-outcome-with-known-variance}

Suppose we want to analyse data \(x_1,\ldots,x_m\) assumed to be
normally distributed with unknown mean \(\mu\) and a \emph{known}
variance of \(\sigma^2\). The expert gives information about
\(\phi={\symbfit{\theta}}=\mu\), which we interpret as a normal
distribution. We equate this distribution with the posterior that we
would get from analysing prior data \(y_1,\ldots,y_n\) with an improper
uniform prior \(p_v(\mu)\) on \(\mu\) and a known sampling variance
\(\sigma^2\). That is, \(N(\overline{y}, \sigma^2/n)\). Therefore, to
make inference about \(\mu\) from data \(x_1,\ldots,x_m\), we could
either

\begin{itemize}
\item
  determine the posterior
  \(p({\symbfit{\theta}}| {\mathbf{x}}, {\mathbf{y}})\) given the
  uniform prior, where \({\mathbf{y}}=\{\overline{y};n\}\).
\item
  determine the posterior \(p({\symbfit{\theta}}| {\mathbf{x}})\) given
  the prior \(N(\overline{y}, \sigma^2/n)\).
\end{itemize}

In each case, the posterior is
\(N\left( (m\overline{x} + n\overline{y}) / (m + n), \sigma^2 / (m + n)\right)\).

If the vague prior \(p_v\) is a more general normal distribution,
following a similar reasoning to the binomial case, we could derive
\({\mathbf{y}}=\{\overline{y};n\}\) analytically in terms of the mean
and variance of the normal prior and the elicited mean and variance.
Note \(n\) does not need to be an integer, since it is sufficient to
know \(\sigma^2/n\), the sampling variance of \(\overline{y}\).

\subsubsection{Normal outcome with unknown variance: using an elicited
predictive
distribution}\label{normal-outcome-with-unknown-variance-using-an-elicited-predictive-distribution}

Now suppose we are analysing data \(x_1,\ldots,x_m\) using a normal
model where both the mean \(\mu\) and variance \(\sigma^2\) are unknown,
and we have a normal-inverse-gamma prior \(p_v({\symbfit{\theta}})\) for
\({\symbfit{\theta}}=(\mu,\sigma^2)\) before obtaining expert
information, which implies a marginal \(t\) prior for \(\mu\) (Bernardo
and Smith 1994). If we then elicited expert information for \(\mu\), we
might derive the prior dataset to be one which, when used to update the
marginal prior, would give the elicited distribution as a posterior.

However, in practice, it is often easier to elicit judgements about
plausible values of the \emph{outcome}, rather than judgements about the
mean. We would then have summaries of a predictive distribution for a
single outcome \(\phi = x_{i}\), given the expert's implicit beliefs
about \((\mu,\sigma^2)\). The prior predictive distribution
\(p_v(\phi)\) is another \(t\) distribution. We would then seek the
prior data \({\mathbf{y}}\), most simply as summary statistics
\({\mathbf{y}}=\{\overline{y};
se=\sigma^2/n\}\), for which using \(p_v(\phi)\) as a prior would
produce posterior summaries agreeing with the expert's information.

In general, numerical methods would be required to derive
\({\mathbf{y}}\) here, which we will explain in
Section~\ref{sec-computing}. In the special case of an improper uniform
\(p_v({\symbfit{\theta}})\) over suitable domains on
\({\symbfit{\theta}}=(\mu,1/\sigma^2)\), the same reasoning as in the
known-variance case would imply setting \(\overline{y}\) equal to the
elicited mean, and \(\sigma^2/n\) equal to the elicited variance. Note
that we are free to choose \({\mathbf{y}}\) to arise from any sampling
model governed by \(\phi\), e.g.~\(y_i \stackrel{i.i.d.}{\sim}
N(\phi,\sigma^2=1)\) which implies \(\overline{y} \sim N(\phi,1/n)\).
This fully defines the data \({\mathbf{x}}\), \({\mathbf{y}}\), and the
hierarchical model (Figure~\ref{fig-dag-pred}) used to analyse it, which
produces our desired posterior for \((\mu,\sigma^2)\).

\section{Computing the prior data in general
models}\label{sec-computing}

These illustrations help to motivate the simple form we have chosen for
the prior data \({\mathbf{y}}\), and show how it would be obtained
analytically in the simplest situations. In general, however, the
expert's distribution \(p_e(\phi)\) and the prior \(p_v(\phi)\) will not
be from the same conjugate family. Numerical methods or approximations
are then needed to determine \({\mathbf{y}}\).

Sometimes \(p_e(\phi)\) would be given as a full probability
distribution, for example as a result of a formal structured elicitation
exercise involving pooling of the judgements of multiple experts. In
other situations, \(p_e(\phi)\) might only be known through
distributional summaries, for example if we were to state a prior
estimate and credible interval for an observable quantity, based on
background knowledge of its plausible values. In either case, to obtain
the prior data \({\mathbf{y}}\), we seek the \({\mathbf{y}}\) for which
\(p_v(\phi | {\mathbf{y}})\) matches \(p_e(\phi)\) or its summaries most
closely.

This is done as follows.

\begin{enumerate}
\def\labelenumi{\arabic{enumi}.}
\item
  A simple approximation \({\mathbf{y}}_0\) to \({\mathbf{y}}\) is
  obtained by conjugacy. The vague prior \(p_v(\phi)\) is approximated
  with a Beta or Normal, the expert's summaries are approximated using
  another Beta or Normal, and the \({\mathbf{y}}_0\) that would convert
  the former to the latter is deduced through conjugate updating.
\item
  To refine this estimate, \({\mathbf{y}}_0\) is used as a starting
  value for an optimisation procedure. For any proposed
  \({\mathbf{y}}^*\), we can

  \begin{enumerate}
  \def\labelenumii{(\alph{enumii})}
  \item
    obtain summaries of the posterior \(p_v(\phi|{\mathbf{y}}^*)\) from
    a Bayesian combination of this dataset with the vague prior
    \(p_v(\phi)\).
  \item
    compute a ``loss'' that measures the closeness of these summaries
    \(p_v(\phi|{\mathbf{y}}^*)\) to summaries of the elicited
    \(p_e(\phi)\).
  \end{enumerate}

  Therefore we can search for the \({\mathbf{y}}\) that minimises this
  loss. The following sections detail how parts of this computation are
  implemented.
\end{enumerate}

If there are multiple quantities of interest informed by distinct
sources of knowledge, the prior datasets are conditionally independent,
so the \({\mathbf{y}}\) for each can be derived separately.

\subsection{Posterior updating by importance
sampling}\label{posterior-updating-by-importance-sampling}

The posterior summaries in part 2(a) can be obtained with importance
sampling. A sample \(\phi_1,\ldots,\phi_R\) from \(p_v(\phi)\) is drawn
by sampling \({\symbfit{\theta}}\) and transforming to
\(\phi=g({\symbfit{\theta}})\), and reweighted using weights defined by
the prior-data likelihood.

Temporarily using \(p\) and \(q\) to denote the posterior (given
\({\mathbf{y}}\)) and prior density respectively, this uses the relation
\(E_p[h(\phi)] = E_q
[ w(\phi) h(\phi) ]\), where the importance weight \(w(\phi) = p(\phi) /
q(\phi)\) is the normalised likelihood of \({\mathbf{y}}\),
\(l({\mathbf{y}}| \phi) /
\int_\phi l({\mathbf{y}}| \phi) q(\phi)\).

Specifically, we estimate the posterior probability \(F(c) = Pr(\phi <
c)\), by taking \(h(\phi) = I(\phi < c)\) and estimating its expectation
as

\begin{equation}\protect\phantomsection\label{eq-importance}{
\hat{F}(c) = \sum_{r=1}^R w_r I(\phi_r < c), \quad \text{with} \quad w_r = l({\mathbf{y}}| \phi_r) / \sum_{s=1}^R l({\mathbf{y}}| \phi_s)
}\end{equation}

When \(\phi\) is an event probability, so that \({\mathbf{y}}=(y,n)\),
the likelihood is simply the probability mass of a Binomial\((n,\phi)\)
at \(y\). When \(\phi\) is a mean of a continuous quantity, so that
\({\mathbf{y}}=(\overline{y},se)\), the likelihood is the PDF of a
\(N(\phi,se^2)\) at \(\overline{y}\).

This importance sampling procedure becomes less efficient as the
posterior becomes more concentrated compared to the prior. However, we
envisage that the prior data technique would generally be used where the
prior data \({\mathbf{y}}\) are weakly but not strongly informative.
Theoretically, the importance weights will have a finite variance, since
the (binomial or normal) likelihood is bounded above.

The Monte Carlo error of \(\hat{F}(c)\) can be quantified
straightforwardly by bootstrapping or redrawing the sample
\(\phi_1,\ldots,\phi_R\), or a delta method approximation to this. The
\(\hat{k}\) diagnostic from Vehtari et al. (2024) can also be used to
check the reliability of the importance sampling, along with an estimate
of the effective sample size.

\subsection{Optimising loss compared to elicited
quantities}\label{optimising-loss-compared-to-elicited-quantities}

In part 2(b), if we are given \(p_e(\phi)\) in terms of quantiles
\(u_1,\ldots,u_m\) and corresponding values of the cumulative
distribution function \(P_e(u_1),\ldots, P_e(u_m)\), we define the loss
as (similar to Oakley (2025)) the mean absolute difference between the
elicited probabilities and the probabilities for proposed prior data
\({\mathbf{y}}\):

\[\frac{1}{m}\sum_{i=1}^m | P_{v|{\mathbf{y}}}(u_i) - P_{e}(u_i) |\]

where \(P_{v|{\mathbf{y}}}(u)\) denotes the CDF \(P(\phi < u)\) implied
by \(p_v(\phi|{\mathbf{y}})\). If \(p_e()\) is given as a full
distribution, then Cramér-von Mises or similar losses could be used (as
in e.g. Manderson and Goudie (2026)).

Recall that we restrict \({\mathbf{y}}\) to comprise a binomial count
and denominator (when \(\phi\) is a probability), or the empirical mean
and standard error for \(n\) unspecified samples from a normal
distribution (when \(\phi\) is the expectation of a continuous outcome).

\begin{enumerate}
\def\labelenumi{(\alph{enumi})}
\item
  In the Binomial case, we are optimising over a two-dimensional
  discrete space \({\mathbf{y}}=(y,n)\). We demonstrate the use of a
  greedy search for this: starting with a current value
  \({\mathbf{y}}={\mathbf{y}}_0\), and computing the loss for every
  \({\mathbf{y}}\) in a small neighbourhood around the current value.
  Then if any \({\mathbf{y}}\) is found with a lower loss than that of
  the current value, the current value is updated to this
  \({\mathbf{y}}\) and the neighbourhood search is repeated. The
  algorithm terminates if the current value is optimal within its
  neighbourhood.
\item
  In the Normal case, as \({\mathbf{y}}=\{\overline{y};se\}\) is a mean
  and standard error, standard optimisation methods over continuous
  spaces can be used.
\end{enumerate}

Note that we will not generally be able to find a \({\mathbf{y}}\) which
gives a posterior that matches \(p_e\) \emph{exactly}, unless the
elicitation procedure producing \(p_e\) is constrained to give
distributions in the family defined by \(p_v(\phi|{\mathbf{y}})\).

Nevertheless, if the \({\mathbf{y}}\) determined from any of these
procedures results in a close agreement between
\(p_v(\phi | {\mathbf{y}})\) and \(p_e(\phi)\), we will be accurately
representing all our explicitly-stated knowledge, and the resulting
posterior given any \({\mathbf{x}}\) and \(p_v({\symbfit{\theta}})\)
follows directly.

Our computational procedure is simpler and generally faster than the
optimisation-based approaches of e.g. Manderson and Goudie (2026) and
Bockting et al. (2025). In those approaches, the optimisation is over
the space of quantities defining the prior on \({\symbfit{\theta}}\).
Calculating the loss compared to the elicited prior on \(\phi\) involves
transforming samples \(\phi = g({\symbfit{\theta}})\), which may be
expensive to do repeatedly during optimisation over alternative
\({\symbfit{\theta}}\). By contrast, our approach only needs one sample
of draws of \(\phi\), which can be reused when computing the loss for
different proposed prior datasets using Equation~\ref{eq-importance}.

We also expect that deriving prior data will not suffer the
identifiability problems of the previous optimisation approaches, since
we expect our method to be used when \(p_v()\) is vague and the elicited
\(p_e(\phi)\) is clearly peaked. Intuitively, the two parts of the prior
dataset (mean and sample size, or mean and standard error) will be
identified, since they would reflect the mean and variance of the
elicited \(p_e(\phi)\). In the previous approaches, the quantities
defining the prior on \({\symbfit{\theta}}\) do not naturally correspond
to different elicited quantities, which often leads to identifability
problems.

\section{Applications}\label{sec-applications}

\subsection{Binary outcome: parametric survival
model}\label{sec-survival}

\begin{figure}

\centering{

\pandocbounded{\includegraphics[keepaspectratio]{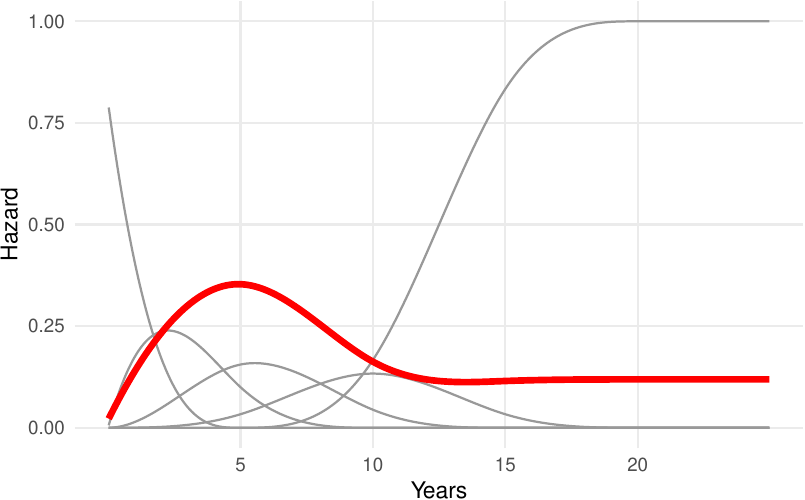}}

}

\caption{\label{fig-mspline-example}An example M-spline parametric
survival model. The hazard is represented as a function of time (red
line), here defined as the weighted sum of 5 basis terms,
\(\eta \sum p_i b_i(t)\). The basis functions \(b_i(t)\) (gray lines)
are non-negative and concentrated on different periods of time.}

\end{figure}%

As an example of eliciting a binary outcome, we consider a parametric
survival model. To inform health policy decisions it is common to fit
parametric survival models to censored survival data from clinical
trials, and ``extrapolate'' over a longer period by estimating expected
lifetime survival. Since data on the longer term are generally weak, it
is often proposed to include elicited information (Forsyth et al. 2025).
However this can be challenging because the parameters of all but the
simplest parametric survival models are hard to interpret.

In a model of this kind (from Jackson (2023)), the hazard function
\(h(t) = \eta \sum_i p_i b_i(t)\) is an M-spline function of time, where
\(b_i(t)\) are basis functions derived from cubic polynomials and
concentrated on different regions of time \(i\) defined by knots
(illustrated in Figure~\ref{fig-mspline-example}); \(\sum p_i = 1\); and
\(\eta\) is a scale parameter that describes the typical level of the
hazard. The basis coefficients are related via a hierarchical model:
\(\log(p_i / p_1) = \mu_i + \sigma \epsilon_i\) for \(i>1\). The
\(\mu_i\) are fixed to special values that define a constant hazard
function \(h(t)\) for \(\sigma=0\), and \(\sigma\) is a hyperparameter
that controls the level of smoothness of the function.

The uncertain parameters \({\symbfit{\theta}}\) comprise \(\eta,\sigma\)
and the \(\epsilon_i\). We suppose that we have chosen knot locations
and 11 basis functions (following recommendations from Timmins et al.
(2025) for this class of models) to span the follow-up period of the
data \({\mathbf{x}}\) we propose to analyse, including the elicited
information. Here we use the example dataset of colon cancer patients
demonstrated in the \texttt{survextrap} package (Jackson 2023).

Before considering elicited information, suppose we have the following
vague priors \(p_v()\):

\begin{itemize}
\item
  \(\log(\eta) \sim N(0, 10^2)\), covering several orders of magnitude
  for the hazard.
\item
  \(\sigma \sim Gamma(2,1)\), designed to allow the data to inform the
  level of flexibility, while maintaining computational stability
  (Timmins et al. 2025).
\end{itemize}

\begin{figure}

\centering{

\pandocbounded{\includegraphics[keepaspectratio]{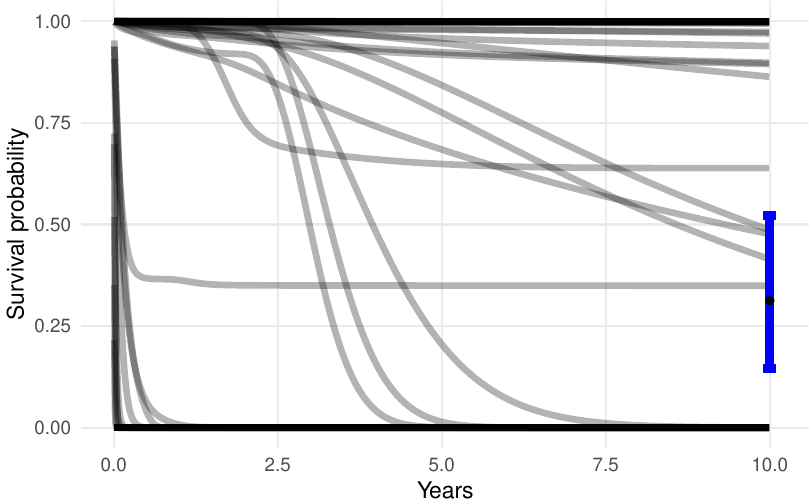}}

}

\caption{\label{fig-surv-prior-samples}50 samples from the vague prior
distribution \(p_v(\phi)\) for the survival function, supplemented with
an elicited median and 95\% credible interval for 10-year survival.}

\end{figure}

The ``random effects'' \(\epsilon_i\) follow a random walk distribution
(described in full in Phillippo et al. (2025)), so that basis
coefficients for adjacent periods of time are expected to be similar. A
sample of 50 survival curves from the prior \(p_v({\symbfit{\theta}})\)
is shown in Figure~\ref{fig-surv-prior-samples}, together with the more
informative elicited survival at 10 years, showing that
\(p_v({\symbfit{\theta}})\) is extremely vague. We then seek to
supplement this with more informative elicited judgements about
survival, informed by data from a similar population. Suppose we
elicited a Beta(7,15) distribution for the survival probability \(\phi\)
at 10 years, which has a 95\% credible interval of 0.15 to 0.52.

As described in Section~\ref{sec-simple} (also in Jackson (2023)) we
might roughly incorporate the elicited judgements in an analysis of
\({\mathbf{x}}\) by interpreting them as a Beta posterior under an
arbitrary weak prior, say Beta(0,0), giving a binomial count and
denominator. This however ignores the fact that \(\phi\) does not have a
Beta(0,0) prior under \(p_v\). This disagreement can be reconciled with
the ``prior data'' approach introduced in this paper.

\subsubsection{Prior data approach}\label{prior-data-approach}

Following the procedure in Section~\ref{sec-computing}, firstly we
determine the initial value \({\mathbf{y}}_0\). A Beta is fitted (by
least squares on CDF values) to a sample of 5000 values from the vague
prior for the survival probability \(\phi\) implied by \(p_v(\phi)\),
resulting in a Beta(0.06,0.08). Comparing this with a ``posterior''
defined by the elicited Beta(7, 15), by conjugacy (and rounding
\(y_0,n_0\) to the nearest integer) we deduce
\({\mathbf{y}}_0 = (y_0,n_0)\) to be (7, 22).

\begin{figure}

\centering{

\pandocbounded{\includegraphics[keepaspectratio]{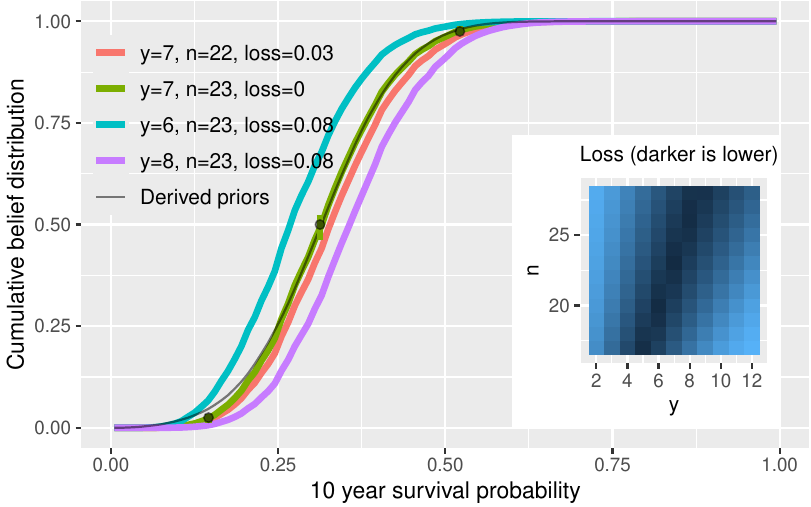}}

}

\caption{\label{fig-surv-cdf}Elicited median and 95\% credible interval
for a 10 year survival probability (black points), and fit of different
``prior data'' representations of this information. For the best-fitting
prior data, error bars (defined as \(\pm\) 1.96 times the Monte Carlo
standard error) are shown for the CDF values corresponding to the
elicited points. The thin black line is the CDF implied by the priors
derived by the method of Manderson and Goudie (2026) (see text). The
grid of loss values for different potential prior data pairs is inset.}

\end{figure}

We suppose we are only given the elicited median and 95\% credible
interval for 10 year survival, so we search for the \({\mathbf{y}}\) for
which \(p_v(\phi|{\mathbf{y}})\) has summaries closest to these, using
the absolute error loss described in Section~\ref{sec-computing}. Using
a neighbourhood around the current \((y,n)\) of \(\pm 5\) in any
direction, this leads to a solution of (7,23). A heatmap of the loss for
a range of values of \(y\) and \(n\) surrounding this solution is shown
in Figure~\ref{fig-surv-cdf}, alongside the CDFs implied by the crude
initial solution \({\mathbf{y}}_0\), the optimum from the greedy
algorithm, and a selection of alternative \({\mathbf{y}}\). The optimal
\((y,n)\) of (7,23) fits the elicited point estimate and credible limits
closely, while the initial value (7, 22) produced by the simple
conjugate method, and a selection of other adjacent \(y\) and \(n\), fit
less well.

Importance sampling is successful here, with estimate \(\hat{k}\) = -1.7
well below the 0.7 threshold (Vehtari et al. 2024), and an effective
sample size of 1877 for the posterior summaries, achieved from a sample
of 50000 drawn from the prior. Computation of a posterior CDF point here
is instant, with a few seconds for a bootstrap Monte Carlo standard
error, and the optimisation procedure also taking only a few seconds.
Under the prior data model, the prior probability that 10 year survival
is less than 0.31 is 0.493, with a Monte Carlo standard error of 0.01,
giving a reasonable reproduction of the originally-elicited prior
probability of 0.5. A larger sample could be drawn easily to reduce this
standard error if a more precise comparison were needed.

\subsubsection{Comparison with ``derived priors''
approach}\label{comparison-with-derived-priors-approach}

We compare our procedure with the method and software of Manderson and
Goudie (2026). Instead of using the vague prior
\(p_v({\symbfit{\theta}})\), \(\log(\eta) \sim N(0,10^2)\),
\(\sigma \sim Gamma(2,1)\), we infer informed priors
\(p_e({\symbfit{\theta}}):\)
\(\log(\eta) \sim N(\mu_\eta, \sigma_\eta^2)\),
\(\sigma \sim Gamma(a_\sigma, b_\sigma)\) for which the implied prior
\(p_e(\phi)\) for 10 year survival is closest to the elicited Beta(7,15)
distribution. This is done using a combination of a controlled random
search and Bayesian optimisation procedure over the space of
\(\big(\mu_\eta, \sigma_\eta, a_\sigma, b_\sigma\big)\) and a
Cramér--von Mises discrepancy to measure closeness. Optimisation took
around 4 minutes, compared to a few seconds for obtaining the optimal
prior data.

The optimal priors of \(\log(\eta) \sim\) Normal(-0.5, \(0.2^2\)) and
\(\sigma \sim\) Gamma(2.9, 7.4) produce a CDF for \(\phi\) which also
fits the elicited points on the Beta distribution closely, and is
practically indistinguishable from the ``prior data'' solution (thin
black line in Figure~\ref{fig-surv-cdf}). However, as discussed in
Manderson and Goudie (2026), it is challenging to determine whether this
solution is unique. There may be a range of priors which fit the
elicited information practically equally well.

By contrast, with the prior data method, the posterior given
\({\mathbf{x}}\) is unique given the choice of a vague prior \(p_v()\).
The expert's additional knowledge above \(p_v()\) is encapsulated in the
prior data, and the prior data can be determined confidently. The choice
of \(p_v()\) is somewhat arbitrary, but its impact could be determined
transparently through sensitivity analysis.

\subsection{Continuous outcome: nonlinear growth
model}\label{sec-growth}

\begin{figure}

\centering{

\pandocbounded{\includegraphics[keepaspectratio]{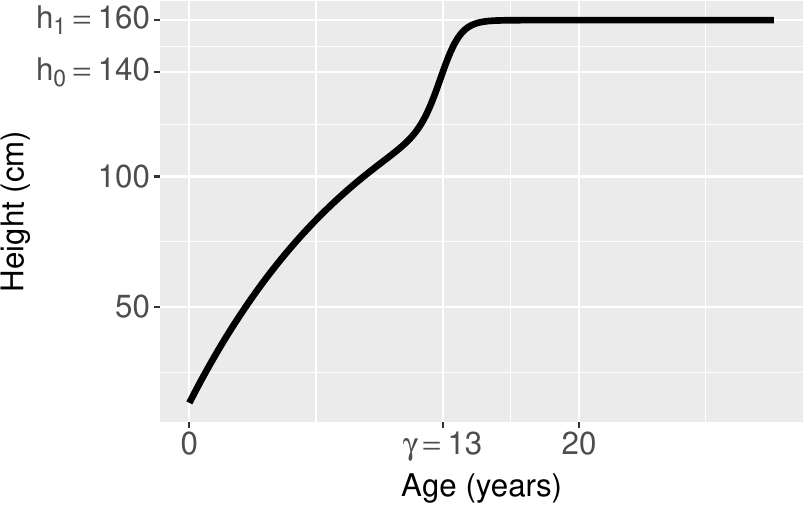}}

}

\caption{\label{fig-height-example}Example of a Preece-Baines height
growth curve with parameters \(h_0=140\), \(h_1=160\), \(\gamma=13\),
\(s_0=0.1\), \(s_1=2\)}

\end{figure}

As an example of informing a model for a continuous quantity by an
elicited predictive distribution, we consider the non-linear regression
model for human height also studied in Manderson and Goudie (2026) and
Hartmann et al. (2020). The model (originally from Preece and Baines
(1978)) is \(y(t) = h(t) + \epsilon\), with
\(\epsilon \sim N(0,\sigma^2)\) and

\begin{equation}\protect\phantomsection\label{eq-height}{
h(t) = h_1 - \frac{2(h_1 - h_0)}{\exp\{s_0(t - \gamma)\} + \exp\{s_1(t-\gamma)\}}
}\end{equation}

where \(y(t)\) is the height in cm at age \(t\), \(h_1\) is the
(asymptotically) fully-grown height, \(h_0\) is the height at some age
\(\gamma\) before reaching \(h_1\), \(\gamma\) is close to (but not
equal to) the age of fastest growth, and \(s_0,s_1\) are related to the
rates of growth in early childhood and in adolescence. An example is
shown in Figure~\ref{fig-height-example}. Thus the parameters do not all
have direct practical interpretations. We want to elicit background
information about the parameters indirectly, via eliciting the expected
height at different ages.

We enforce constraints on the parameters \(0 < h_0 < h_1\) and
\(s_1 > s_0\) by parameterising in terms of
\({\symbfit{\theta}}= (h_1, p_h, s_0, \delta_s, \gamma, \sigma)\), with
\(h_0=h_1 p_h\), \(0< p_h < 1\), \(s_1 = s_0 + \delta_s\),
\(\delta_s > 0\). \(\gamma\) is constrained to be between age 0 and 20
years.

\begin{figure}

\centering{

\pandocbounded{\includegraphics[keepaspectratio]{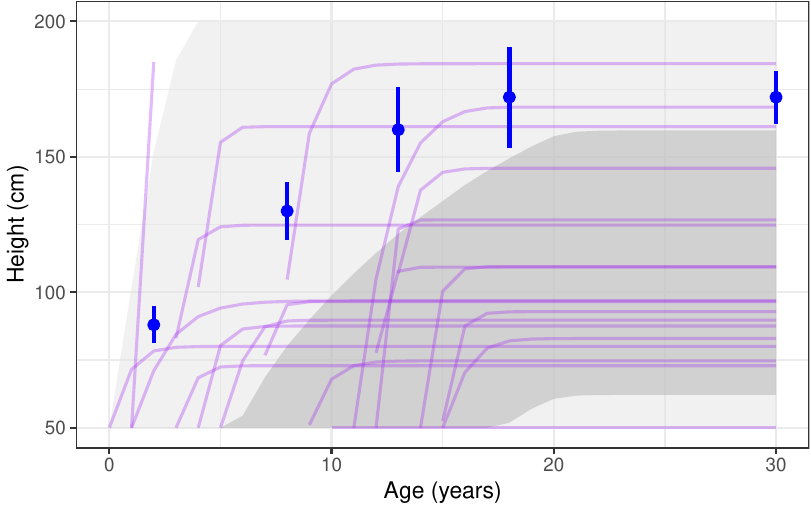}}

}

\caption{\label{fig-height-vague-priors}Vague prior distribution for
height in terms of age, with 20 sampled curves (purple) and 50\% and
95\% credible bands (gray), and elicited mean and 95\% credible
intervals for height at five specific ages (blue)}

\end{figure}

For the uninformed priors \(p_v({\symbfit{\theta}})\), we use
log-normal\((\log(100),0.7)\) for \(h_1\), log-normal\((0,0.5)\) for
\(s_0\) and \(\delta_s\), U(0,1) for \(p_h\), and U(0,20) for
\(\gamma\). Jointly these are designed to cover many more orders of
magnitude than a plausible range of height, while avoiding computational
overflow in the prior predictive distribution. A sample of 20 curves of
the expected height by age from the prior distribution implied by
\(p_v({\symbfit{\theta}})\) is plotted in
Figure~\ref{fig-height-vague-priors}. Note the expected height is not
positive for all parameter combinations under \(p_v()\), but positivity
will be ensured in practice when we include elicited information.

We also suppose the measurement error \(\sigma\) is expected to be low,
and include this substantive knowledge in \(p_v()\) as a
log-normal(0,0.2) prior. For simplicity of illustration (as in Manderson
and Goudie (2026) and Hartmann et al. (2020)) we do not model
heterogeneity between individuals.

To introduce knowledge about the plausible growth curves for some
population, we will suppose we have elicited the between-person
distribution of height at five different ages (independently for
different ages, see the Discussion). These are taken from data used in
Manderson and Goudie (2026) (after Hartmann et al. (2020)). Quantiles of
this elicited distribution are illustrated in
Figure~\ref{fig-height-vague-priors}.

\subsubsection{Computing prior data for a normal
outcome}\label{computing-prior-data-for-a-normal-outcome}

The elicited judgements are assumed to be implicitly informed by prior
datasets of the form \({\mathbf{y}}_i = (\overline{y}_i, se_i)\) for
ages indexed by \(i=1,\ldots,5\), assumed to be generated independently
from the height model (Equation~\ref{eq-height}). We could conceive
these as summaries of observations of people of these ages. The prior
data are then deduced by both the simple conjugate method and the
optimisation method, given a Monte Carlo sample of the predicted
individual height \(\phi_i\) under \(p_v()\) for each \(i\).

\paragraph{Conjugate method}\label{conjugate-method}

Firstly a rough approximation \({\mathbf{y}}_{i0}\) to
\({\mathbf{y}}_i\) is made by fitting a normal distribution to the
sample of \(\phi_i\), and deducing the data for which the posterior from
a conjugate update of this normal distribution would agree with the
elicited normal distribution. The mean and standard error
\({\mathbf{y}}_{i0}\) are close to the elicited mean and standard
deviation (Table~\ref{tbl-height-pdata}) since for each age,
\(p_v(\phi)\) is practically flat, covering many orders of magnitude.

\begin{longtable}[]{@{}
  >{\raggedleft\arraybackslash}p{(\linewidth - 6\tabcolsep) * \real{0.0408}}
  >{\raggedright\arraybackslash}p{(\linewidth - 6\tabcolsep) * \real{0.3265}}
  >{\raggedright\arraybackslash}p{(\linewidth - 6\tabcolsep) * \real{0.3163}}
  >{\raggedright\arraybackslash}p{(\linewidth - 6\tabcolsep) * \real{0.3163}}@{}}

\caption{\label{tbl-height-pdata}Summaries for elicited distribution for
height at each age, and corresponding prior data derived using the
conjugate and optimised method.}

\tabularnewline

\toprule\noalign{}
\begin{minipage}[b]{\linewidth}\raggedleft
Age
\end{minipage} & \begin{minipage}[b]{\linewidth}\raggedright
Elicited distribution mean (SD)
\end{minipage} & \begin{minipage}[b]{\linewidth}\raggedright
Conjugate prior data mean (SE)
\end{minipage} & \begin{minipage}[b]{\linewidth}\raggedright
Optimised prior data mean (SE)
\end{minipage} \\
\midrule\noalign{}
\endhead
\bottomrule\noalign{}
\endlastfoot
2 & 88 (3.5) & 88 (3.5) & 88.1 (3.5) \\
8 & 130 (5.5) & 130 (5.5) & 130.7 (5.3) \\
13 & 160 (8) & 160 (8) & 160.9 (8) \\
18 & 172 (9.5) & 172.3 (9.5) & 173 (9.4) \\
30 & 172 (5) & 172.2 (5) & 172.3 (5) \\

\end{longtable}

\begin{figure}

\centering{

\pandocbounded{\includegraphics[keepaspectratio]{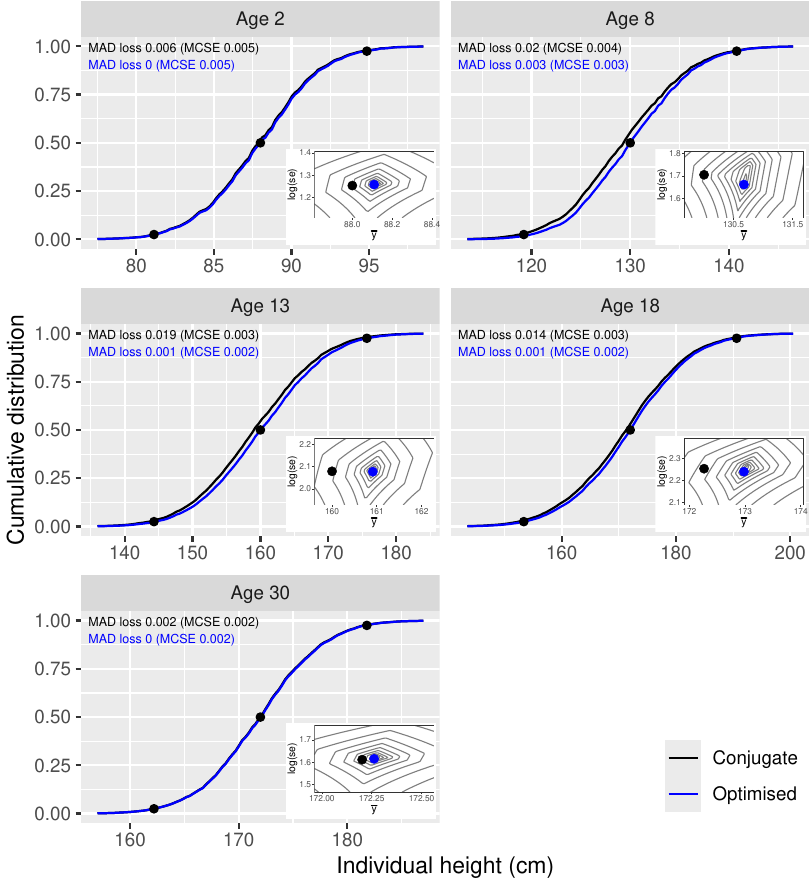}}

}

\caption{\label{fig-height-cdf}Elicited quantiles for height at five
ages (\(i=1,\ldots,5\)), and the fitted distribution
\(p_v(\phi_i|{\mathbf{y}})\) for this quantity from the ``prior data''
method implemented in two different ways. Mean absolute difference (MAD)
loss representing the discrepancy between the elicited and fitted
probabilities, and their Monte Carlo standard errors, shown. The inset
contour plot illustrates the loss surface over \(\overline{y}\) and
\(\log(se)\).}

\end{figure}

Figure~\ref{fig-height-cdf} compares the elicited quantiles for
individual height with the distribution for individual height implied by
the prior data \({\mathbf{y}}_{i0}\), that is, the posterior from
combining \(p_v()\) with \({\mathbf{y}}_{i0}\), obtained by importance
sampling.

The mean absolute difference between the elicited and ``prior data''
probabilities (Section~\ref{sec-computing}) is also shown, as the
``loss'' measuring the faithfulness of this ``prior data'' distribution
to the elicited information, with associated bootstrap Monte Carlo
standard error (MCSE).

\paragraph{Optimisation method}\label{optimisation-method}

While the prior data distribution is close to the elicited information
in this case, we investigate whether this can be improved further by
dropping the normality assumption for \(p_v(\phi)\) through an
optimisation procedure, as outlined in Section~\ref{sec-computing}.

For each age, 2D optimisation over the potential values of
\(\overline{y}\) and \(\log(se)\) using the Nelder-Mead method, starting
at the conjugate solution, converges quickly to a solution, illustrated
in the contour plots inlaid in each panel of
Figure~\ref{fig-height-cdf}. The figure shows that the optimised
solution matches the elicited CDF points without the slight error shown
by the conjugate solution.

As with the survival example, the importance sampling procedure is
successful, giving \(\hat{k}\) values under 0.7 for each age. The
procedure is efficient enough to achieve Monte Carlo standard errors for
the loss estimates of under 1\% (Figure~\ref{fig-height-cdf}),
corresponding to effective sample sizes ranging from 566 to 3578 in the
context of a sample of 50000 produced instantly from the prior.

\subsubsection{Height example:
conclusions}\label{height-example-conclusions}

For this example, elicited means and standard deviations correspond
intuitively to prior data consisting of very similar means and standard
errors (Table~\ref{tbl-height-pdata}), as expected given that the prior
\(p_v()\) that excludes this information is very vague. In this
situation, the rough conjugate method for deriving the prior data is
acceptable, but it can be improved if needed without much computational
expense.

\section{Extensions to models with covariates}\label{sec-covariates}

In the previous examples, we supplied elicited information on a
probability or expectation, assumed to refer to a homogeneous
population, in models without covariates. In many models, however,
parameters \({\symbfit{\theta}}\) may include covariate effects. If
these effects apply to interpretable parameters (e.g.~hazard ratios in
Section~\ref{sec-survival}, or effects on \(h_1\) in
Section~\ref{sec-growth}) then we could elicit priors for those
parameters directly.

If the effects apply to parameters which are not directly interpretable,
such as \(s_0\) or \(s_1\) in the height model, then ``prior data'' can
be used to indirectly inform these effects.

\subsection{Eliciting absolute outcomes by
subgroup}\label{eliciting-absolute-outcomes-by-subgroup}

To use the ``prior data'' method as described to inform covariate
effects, we would need to elicit observable outcomes, either

\begin{itemize}
\item
  conditionally on combinations of values for all covariates, or
\item
  for one or more populations defined by values of one covariate, but
  standardised over the others.
\end{itemize}

To use prior data for a standardised outcome, suppose there are
subgroups defining covariate combinations, indexed by \(g\), and the
probability of being in subgroup \(g\) is known as \(q_g\), which might
come from the proportions observed in a dataset.

\begin{enumerate}
\def\labelenumi{(\alph{enumi})}
\item
  \textbf{Binary outcome}. Suppose that in subgroup \(g\), the
  probability of the outcome occurring is \(p_g\). The quantity \(\phi\)
  we elicit is then the \emph{population average} outcome probability
  \(\phi = \sum_g q_g p_g\). We can still conceive the prior data as a
  Binomial outcome \((y,n)\) with probability \(\phi\), noting that this
  is equivalent to a set of \(y\) ones and \(n-y\) zeroes, with each
  individual in this set generated from a mixture of Bernoulli
  distributions with probabilities \(p_g\) and mixing weights \(q_g\).
\item
  \textbf{Continuous outcome}. Instead of an expected outcome
  \(\phi = \mu\) in a homogeneous population, we would elicit an average
  over the subgroups, \(\phi = \sum_g q_g \mu_g\). We then conceive a
  prior dataset \((\overline{y},se)\), where \(\overline{y}\) is an
  average of the outcomes in a mixed population observed by the expert,
  and the outcome for each individual in this population is generated
  from a mixture of normals. Under the central limit theorem,
  \(\overline{y}\) can be modelled approximately as a normal with mean
  \(\phi\) (or exactly, as another mixture of normals). The elicited
  variance \(se^2\) represents both within-subgroup and between-subgroup
  variability.
\end{enumerate}

\subsection{Eliciting effects on absolute
outcomes}\label{sec-elic-effects}

An extension to the prior data method would be needed if instead of
eliciting outcomes by subgroup, we elicited a baseline outcome and the
\emph{effect} of a covariate on that outcome. We might prefer to do this
if we could make a weak judgement about the expected outcome (say,
within an order of magnitude), but we were confident that the outcome
would not be affected much by the covariate. In that situation, the
elicited distributions for the outcome given covariate values of 0 and 1
(say) would be correlated. The prior data method as described assumes
that elicited distributions for different quantities are independent
sources of information.

To account for the correlation, we would have to define a joint model
for the prior datasets. For example, suppose we have an observable
quantity \(\phi_0, \phi_1\) for two different values of a (binary or
continuous) covariate, and we have elicited distributions for \(\phi_0\)
and the ratio or difference between \(\phi_0\) and \(\phi_1\). We aim to
define prior datasets \({\mathbf{y}}_k = (y_k, n_k), k=0,1\). We would
model \(y_0 \sim Bin(n_0, \phi_0)\), \(y_1 \sim Bin(n_1, \phi_1)\) where
\(\phi_0\) and \(\phi_1\) are correlated in their joint posterior given
\(y_0,y_1\). The computational procedure from
Section~\ref{sec-computing} might be generalised as follows:

\begin{enumerate}
\def\labelenumi{\arabic{enumi}.}
\item
  generate a sample from \(p_v(\phi_0, \phi_1)\),
\item
  for a proposed \({\mathbf{y}}_0,{\mathbf{y}}_1\), compute a joint loss
  describing the fit of the posterior
  \(p_v(\phi_0,\phi_1 | {\mathbf{y}}_0,{\mathbf{y}}_1)\) to the elicited
  joint distribution,
\item
  optimise this loss over the space of different
  \({\mathbf{y}}_0,{\mathbf{y}}_1\).
\end{enumerate}

With \(p\) covariates modelled in this way, the importance sampling
would have to summarise a \(p+1\)-dimensional (instead of the previous
1-dimensional) posterior, and the optimisation would be over \(2(p+1)\)
quantities.

\section{Discussion}\label{discussion}

This paper proposes a conceptually simple method for using elicited or
informal judgements in Bayesian models. The method conceives expertise
or judgement as being implicitly obtained from observation. The ``prior
data'' is an explicit quantitative summary of what might have been
observed --- which we assume is either an empirical average and standard
error, or a count and denominator. Given an elicited distribution for an
observable, we can derive the prior data, and analyse it jointly with
observed data under a prior representing any previous information.

The ``prior data'' technique is most useful for models whose parameters
cannot be easily interpreted in real-world terms --- as is typical for
flexible statistical models designed to fit data well. Instead of
calibrating priors to match judgements about observables, we can
directly state our information about those observables, and include it
in the model. Conversely, the method is less useful if the model and its
parameters are already designed to represent scientific theories or
mechanisms. Greenland (2006), however, advocated the routine
representation of priors as data, as a way to reconcile frequentist and
Bayesian statistics, and as an aid to understanding the influence of
priors. Our paper formalises the principles and practice of converting
priors to data.

We note that as part of using prior data, we still have to specify vague
priors for hard-to-interpret parameters. In practice we chose the
vaguest possible for which computation was not problematic. We
acknowledge the choice of distribution, parameterisation and scale is
still arbitrary, but we see this as a strength of the method, in that it
compels an analyst to declare openly that they do not know anything
about these parameters beyond the information in the observables.
Sensitivity analysis for uncertain priors is a familiar part of Bayesian
analysis, and there are techniques for doing this systematically
(Kallioinen et al. 2024).

A restriction of the method as currently implemented is that the prior
datasets should be conditionally independent of each other and of the
observed data, given the parameters, though we described a potential
extension in Section~\ref{sec-elic-effects}. For greatest convenience,
quantities should be elicited using parameterisations that correspond to
independent sources of knowledge. In the height example, our elicited
distributions for height at 5 ages were analogous to observations from 5
sets of people, each set of a different common age. A more realistic
model for acquisition of knowledge would imagine observing some
individuals at multiple ages, which would result in a correlated
distribution. The techniques might be extended to handle more complex
prior data structures and correlated quantities, however, expert
elicitation of multiple, correlated quantities is well known to be
difficult (O'Hagan et al. 2006).

More broadly, a limitation of any analysis that uses elicited
information is the quality of that information. Rather than relying on
formal elicitation, however, we envisage that ``prior data'' might also
be used as a source of ``weakly informative'' prior information for
parameters whose plausible values we are unsure of: instead of putting
the prior on the parameter, we would put a prior on an observable (whose
plausible values we know), and convert that to prior data.

Computation is generally simple. We avoid the problems of
non-identifiability that previous optimisation procedures for
calibrating priors were prone to. The prior data can be deduced roughly
from the elicited information and a sample from the initial prior by an
easy conjugate approximation, or more precisely by a numerical procedure
based on importance sampling and optimisation. These procedures are
cheap as long as a sample from the prior can be generated cheaply, which
may not hold when the quantities of interest are very complex functions
of the parameters. We note that an expert's ``true'' belief distribution
is unknowable in general, and our approach is similar in principle to
the familiar task in elicitation of fitting a distribution to elicited
summaries (Oakley 2025).

Priors in Bayesian models can serve different purposes, e.g.~as a way of
specifying relevant background information, or for stabilising
computation (Gelman et al. 2020). Either way, we hope that the use of
``prior data'' can be a helpful addition to the Bayesian toolkit.

An R package \texttt{priordata}, implementing the procedures to derive
the prior data, is provided at
\url{https://chjackson.github.io/priordata}, with full documentation and
worked examples. Code based on this package to fully reproduce the
analyses in this paper is provided at
\url{https://github.com/chjackson/priordata_paper}.

\subsection{Acknowledgements}\label{acknowledgements}

The authors are grateful to David Pascall and Craig Dunipace for helpful
conversations. The authors were supported by the Medical Research
Council, programme grant code MC\_UU\_00040/04. For the purpose of open
access, the authors have applied a Creative Commons Attribution (CC BY)
licence to any Author Accepted Manuscript version arising from this
submission.

\section*{References}\label{references}
\addcontentsline{toc}{section}{References}

\protect\phantomsection\label{refs}

\end{document}